\documentclass[runningheads]{llncs}
\usepackage[T1]{fontenc}
\usepackage{graphicx}
\usepackage{float}
\begin{document}
\raggedbottom
\title{Propellant Transport Modeling of Atmosphere-Breathing Electric Propulsion Using a DSMC-Centered Numerical Framework}
\titlerunning{ABEP Propellant Transport Modeling}
%
\author{Geonwoong Moon\inst{1}\orcidID{0000-0002-9726-4920} \and
Minwoo Yi\inst{2}\orcidID{0000-0003-2965-1133} \and
Eunji Jun\inst{1*}\orcidID{0000-0001-7403-6784}}
\authorrunning{G. Moon et al.}
%
\institute{Korea Advanced Institute of Science and Technology, Daejeon, Republic of Korea \and
Agency for Defense Development, Daejeon, Republic of Korea\\
$^*$Corresponding author: \email{eunji.jun@kaist.ac.kr}}
\maketitle              
\begin{abstract}
Atmosphere-breathing electric propulsion (ABEP) offers a potential solution for sustained drag compensation in very-low-Earth-orbit (VLEO) by capturing atmospheric gas \textit{in situ} and using it as propellant for electric propulsion (EP). Accurate analysis of the gas capture and utilization process requires a multiscale, multiphysics approach because the rarefied gas undergoes compression, phase change, and plasma discharge as it passes through the ABEP system. This study develops a unified particle-based numerical framework centered on the direct simulation Monte Carlo (DSMC) method and presents its applications for modeling propellant transport through the intake, flow channel, thruster, and spacecraft platform. First, the relationship between the captured gas kinetics and the geometry of a passive intake is characterized to derive an optimized intake design. Second, a cryogenic storage system is investigated to enhance the transport and pressurization of the captured gas, and the performance of the integrated intake--storage assembly is quantified. Third, the exhaust plasma plume generated using atmospheric propellant is analyzed under VLEO ambient conditions, focusing on ion backflow. Finally, the resulting propellant transport characteristics are incorporated into a system-level assessment of the power balance and the feasibility of complete drag compensation in VLEO.

\end{abstract}
\section{Introduction}

The residual atmosphere in very-low-Earth-orbit (VLEO) produces substantial aerodynamic drag, requiring continuous thrust to maintain orbital altitude~\cite{Huh2025}. Although electric propulsion (EP) is highly propellant-efficient, its finite onboard propellant supply limits mission lifetime. Atmosphere-breathing electric propulsion (ABEP) addresses this constraint by capturing the surrounding rarefied gas \textit{in situ} and using it as the EP propellant~\cite{Moon2026ast,Moon2022intake,Moon2022plume,Yi2025}. By replacing a conventional propellant tank with an atmospheric intake, ABEP may enable sustained operation at altitudes of approximately 160--250 km~\cite{Tisaev2022,Ko2023}.

\begin{figure}[htb!]
\centering
\includegraphics[width=0.9\textwidth]{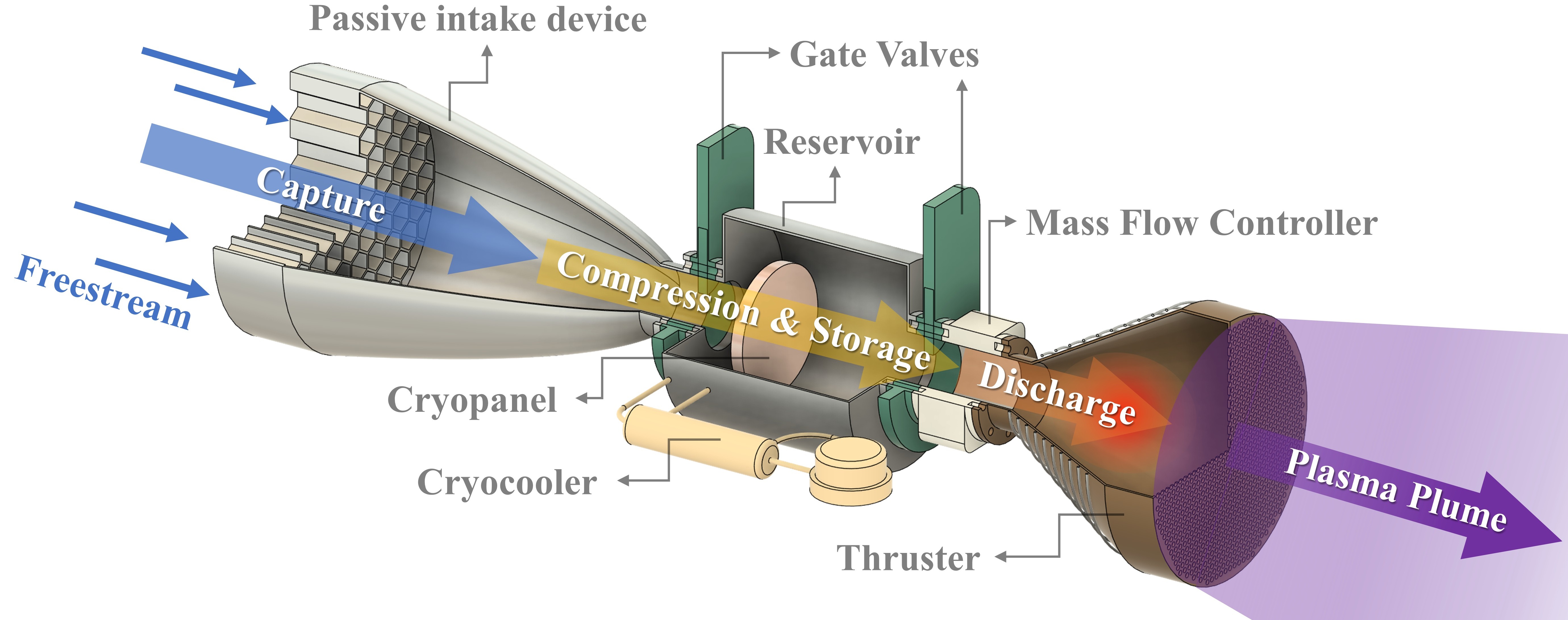}
\caption{Schematic of the ABEP propellant-transport process.}
\label{fig:abep_schematic}
\end{figure}

The propellant transport in an ABEP system is illustrated in Fig.~\ref{fig:abep_schematic}. The VLEO freestream is first captured by an intake and guided into a flow channel. Storage and compression mechanisms may be incorporated into the flow channel to condition the captured gas before it reaches the thruster~\cite{Moon2024ast}. The thruster then ionizes and accelerates the atmospheric propellant, producing a plasma plume and the thrust required for drag compensation~\cite{Moon2023psst}. Sustained operation therefore requires efficient propellant transport through all stages, including capture, compression, discharge, and exhaust. Previous studies have used different modeling approaches for the intake, flow channel, and thruster~\cite{Andreussi2022}. This fragmented modeling makes it difficult to describe propellant transport consistently across subsystem interfaces. 

This study first examines flow rarefaction, hyperthermal freestream motion, and gas--surface interactions in the VLEO environment to establish an appropriate numerical approach. Based on these characteristics, a unified particle-based numerical framework centered on the direct simulation Monte Carlo (DSMC) method is developed to model propellant transport throughout the ABEP system. DSMC resolves rarefied neutral-gas flow, while supplementary kinetic models account for phase change and plasma discharge. The framework is applied to characterize intake geometry and performance, analyze the cryogenic flow channel and exhaust plasma plume, and assess spacecraft-level drag compensation feasibility. 

\section{Numerical Framework}

\subsection{VLEO Atmospheric Flow Characteristics}

\begin{figure}[htb!]
\centering
\begin{minipage}[t]{0.495\textwidth}
  \centering
  \includegraphics[width=\linewidth]{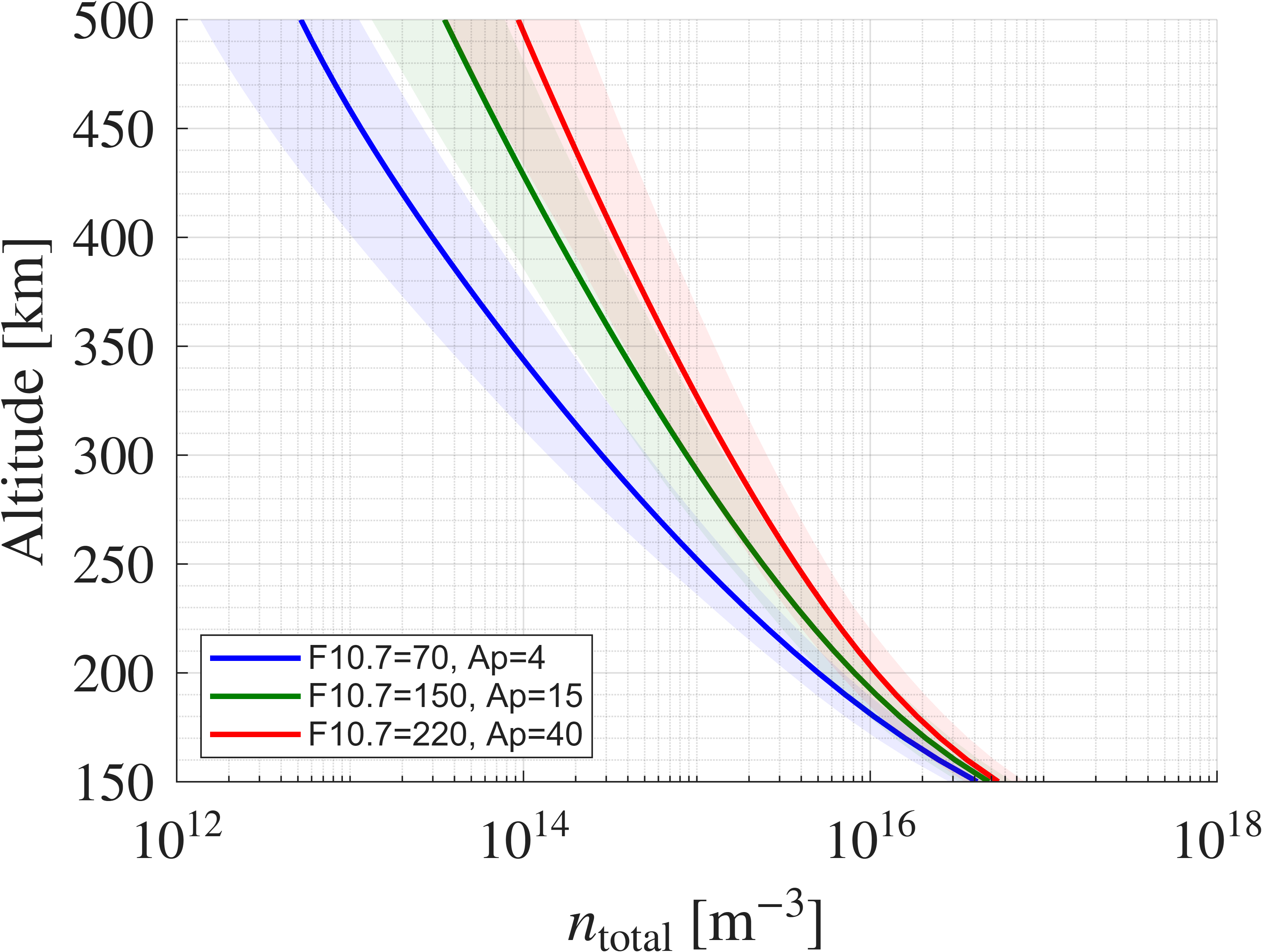}\\[-0.3em]
  {\small (a) Number density.}
\end{minipage}\hfill
\begin{minipage}[t]{0.495\textwidth}
  \centering
  \includegraphics[width=\linewidth]{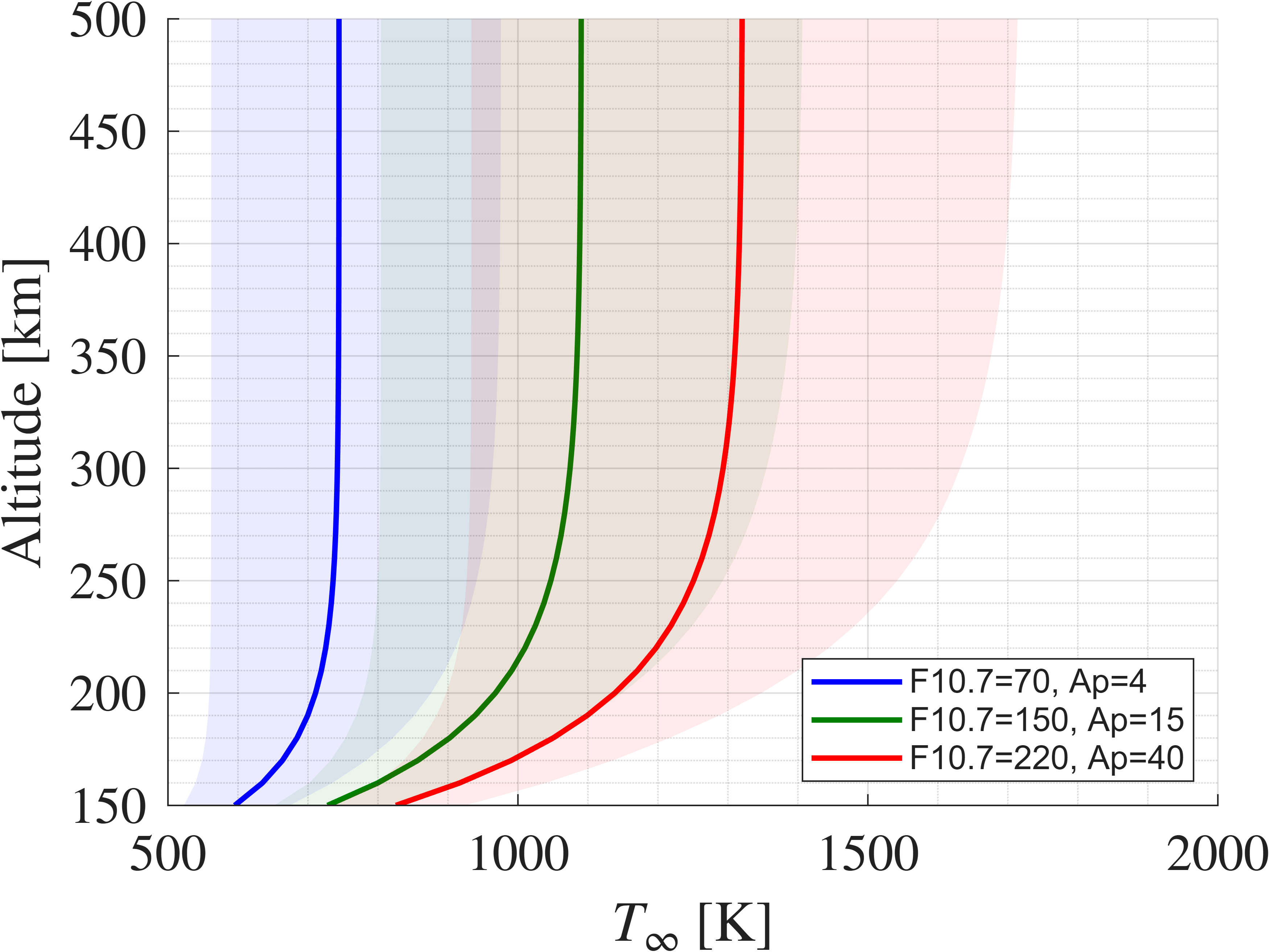}\\[-0.3em]
  {\small (b) Temperature.}
\end{minipage}\\[0.7em]
\includegraphics[width=0.90\textwidth]{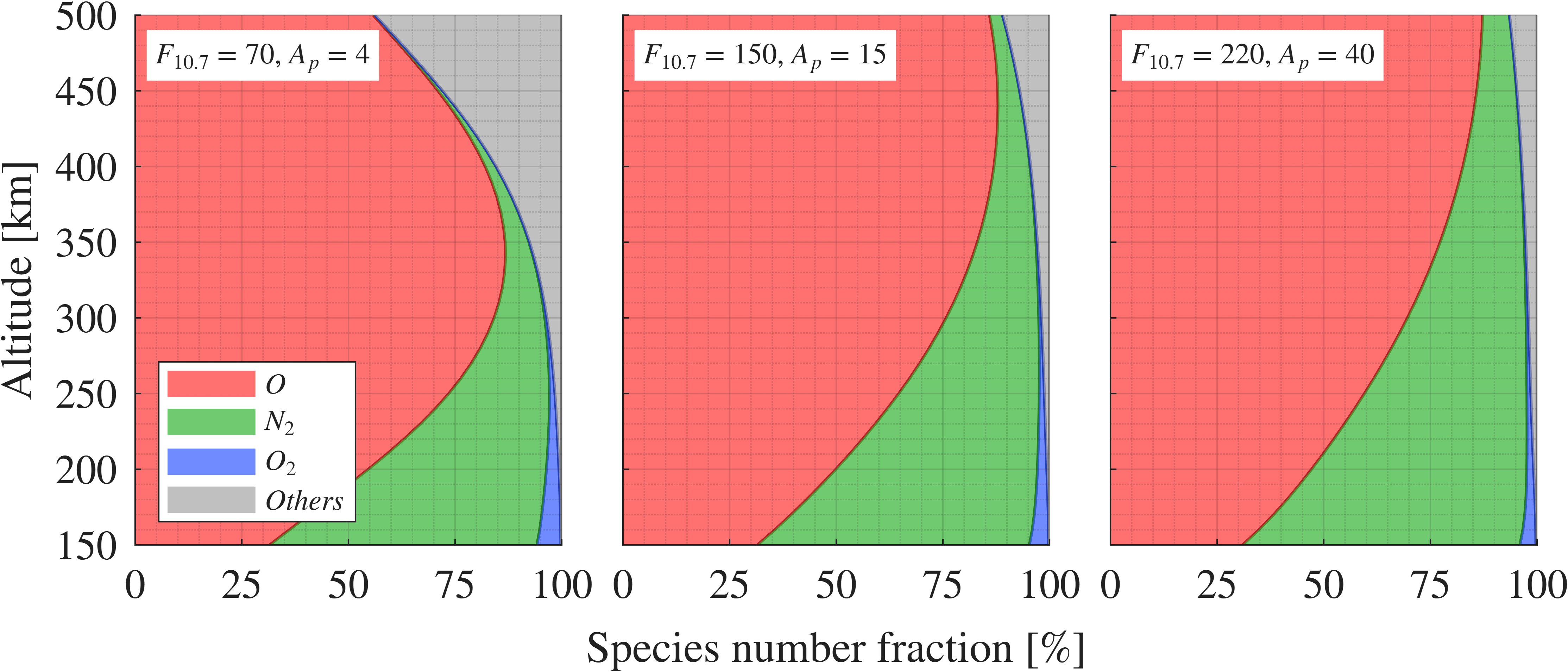}\\[-0.3em]
{\small (c) Chemical composition.}
\caption{Atmospheric properties in VLEO under different solar activity conditions.}
\label{fig:vleo_atmosphere}
\end{figure}

Fig.~\ref{fig:vleo_atmosphere} compares atmospheric properties predicted by the NRLMSISE-00 model under three levels of solar and geomagnetic activity~\cite{Picone2002}. The solid lines represent geographically averaged values, while the shaded regions indicate temporal and spatial variability. Within the VLEO regime, the total number density $n_{total}$ spans approximately $\mathcal{O}(10^{13})$--$\mathcal{O}(10^{16}) m^{-3}$, while the temperature rises from 500 K to 1700 K with increasing altitude and solar activity. The composition profiles show that atomic oxygen (AO) becomes the dominant species above 200 km. These variations determine the incident particle flux, thermal motion, aerodynamic drag, and intake performance of an ABEP system.

\begin{figure}[htb!]
\centering
\begin{minipage}[t]{0.495\textwidth}
  \centering
  \includegraphics[width=\linewidth]{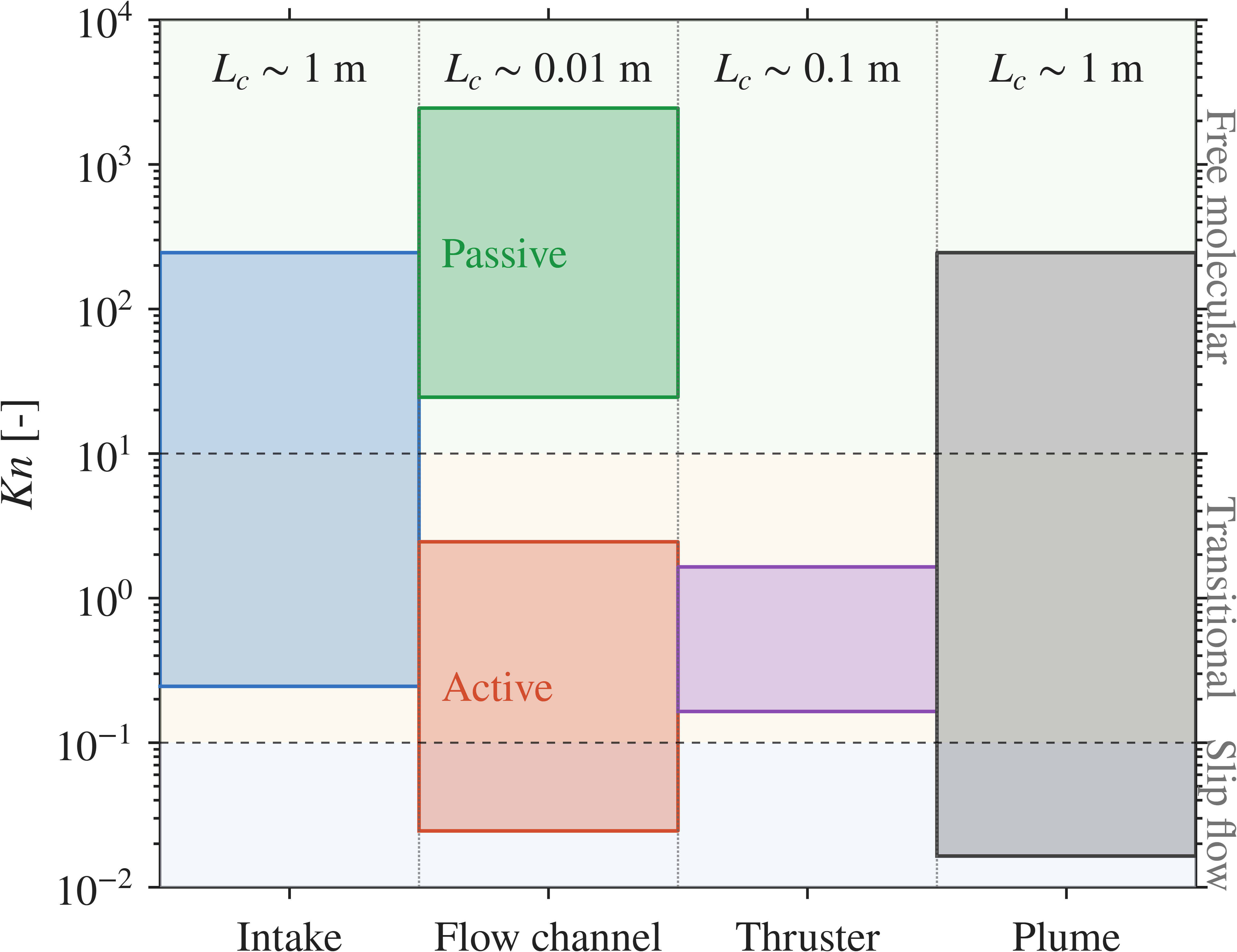}\\[-0.3em]
  {\small (a) $Kn$ and flow regimes at 200 km.}
\end{minipage}\hfill
\begin{minipage}[t]{0.495\textwidth}
  \centering
  \includegraphics[width=\linewidth]{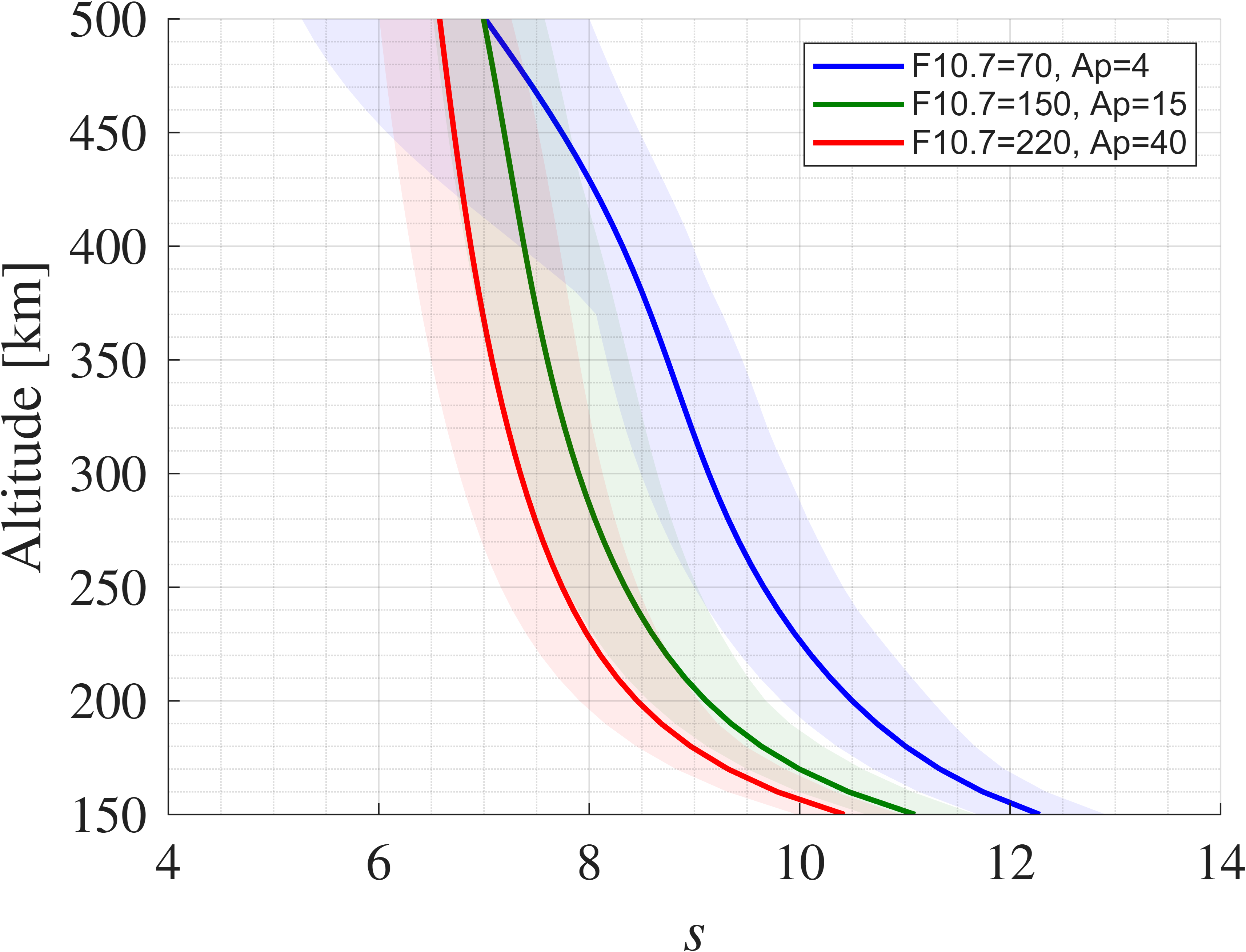}\\[-0.3em]
  {\small (b) Speed ratio of the freestream.}
\end{minipage}
\caption{Kinetic characteristics of ABEP propellant transport.}
\label{fig:vleo_kinetic_characteristics}
\end{figure}

The degree of rarefaction in the ABEP propellant transport can be quantified by the Knudsen number
\begin{equation}
    Kn=\frac{\bar{\lambda}}{L_c},
    \label{ch1:eq:Knudsen}
\end{equation}
where $\bar{\lambda}$ is the mean free path and $L_c$ is the characteristic length. Because both quantities vary along the propellant path, the flow regime varies among the intake, flow channel, thruster, and plume. Fig.~\ref{fig:vleo_kinetic_characteristics}(a) shows the range of $Kn$ for ABEP subsystems operating at an altitude of 200 km. Assuming $L_c=1$ m for the intake, the captured gas can span the free-molecular flow (FMF) and transitional regimes. In a flow channel with a centimeter-scale diameter, propellant transport may remain in the FMF regime; however, an active compression mechanism can shift the flow into the transitional or slip-flow regime. The expanding plume again approaches the FMF regime. This broad range of $Kn$ motivates a particle-based kinetic treatment throughout the ABEP system. 


The VLEO freestream is hyperthermal because the orbital velocity of approximately 8 km/s is much greater than the thermal velocity. This relation is expressed by the speed ratio
\begin{equation}
    s=\frac{v_b}{v_{mp}}=\frac{v_b}{\sqrt{2k_B T_\infty/\bar{m}}},
    \label{ch1:eq:speed_ratio}
\end{equation}
where $v_b$ is the bulk velocity, $v_{mp}$ is the most probable thermal velocity, $k_B$ is the Boltzmann constant, $T_\infty$ is the freestream temperature, and $\bar{m}$ is the mean molecular mass. Fig.~\ref{fig:vleo_kinetic_characteristics}(b) shows that $s$ remains greater than five over the considered altitude range but varies with altitude and solar activity. This variability can introduce significant errors in analytical estimates of VLEO spacecraft aerodynamics~\cite{Ko2023}.

AO adsorption and erosion can modify surface chemistry and promote diffuse particle reflection~\cite{Huh2025}. The predominance of AO shown in Fig.~\ref{fig:vleo_atmosphere}(c) therefore influences gas--surface interactions (GSIs) in ABEP systems, altering both intake performance and spacecraft aerodynamics. Variations in GSI characteristics should be considered through kinetic analysis.

\subsection{DSMC-centered Numerical Framework}

\begin{figure}[htb!]
\centering
\includegraphics[width=0.9\textwidth]{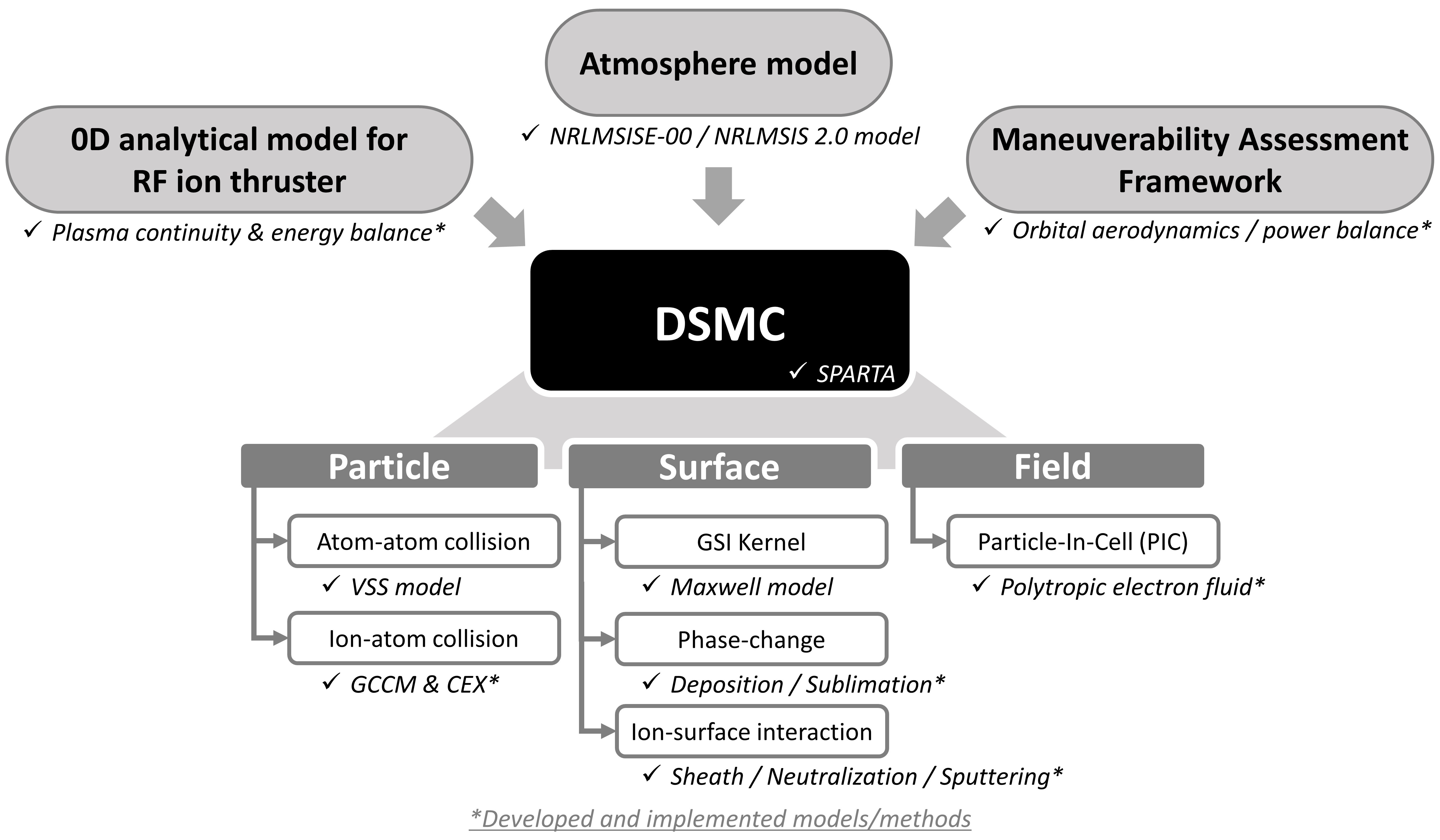}
\caption{Numerical framework for modeling ABEP propellant transport.}
\label{fig:dsmc_framework}
\end{figure}

The DSMC method is a kinetic simulation technique suitable for modeling multiscale rarefied gas flows. This study establishes a DSMC-centered numerical framework using SPARTA, developed by Sandia National Laboratories. Fig.~\ref{fig:dsmc_framework} illustrates the structure of the framework. SPARTA provides the central method, while external models and internally implemented modules extend the framework to multiphysics analyses of ABEP subsystems. For the intake, the atmospheric model defines the freestream conditions under selected solar and geomagnetic activity levels. For the flow channel, phase-change deposition and sublimation models are incorporated to investigate cryogenic storage~\cite{Moon2026ast,Moon2024ast}. For the thruster, a 0D analytical model for RF ion thruster predicts the discharge and exhaust conditions, while the hybrid particle-in-cell (PIC) method and ion--atom and ion--surface interaction models enable the simulation of charged particles in the plume flow~\cite{Moon2023psst,Moon2025iepc}. At the platform level, the maneuverability assessment framework evaluates the feasibility of spacecraft drag compensation.

\section{Applications to ABEP Propellant Transport}

\begin{figure}[htb!]
\centering
\begin{minipage}[t]{0.36\textwidth}
  \centering
  \includegraphics[width=\linewidth]{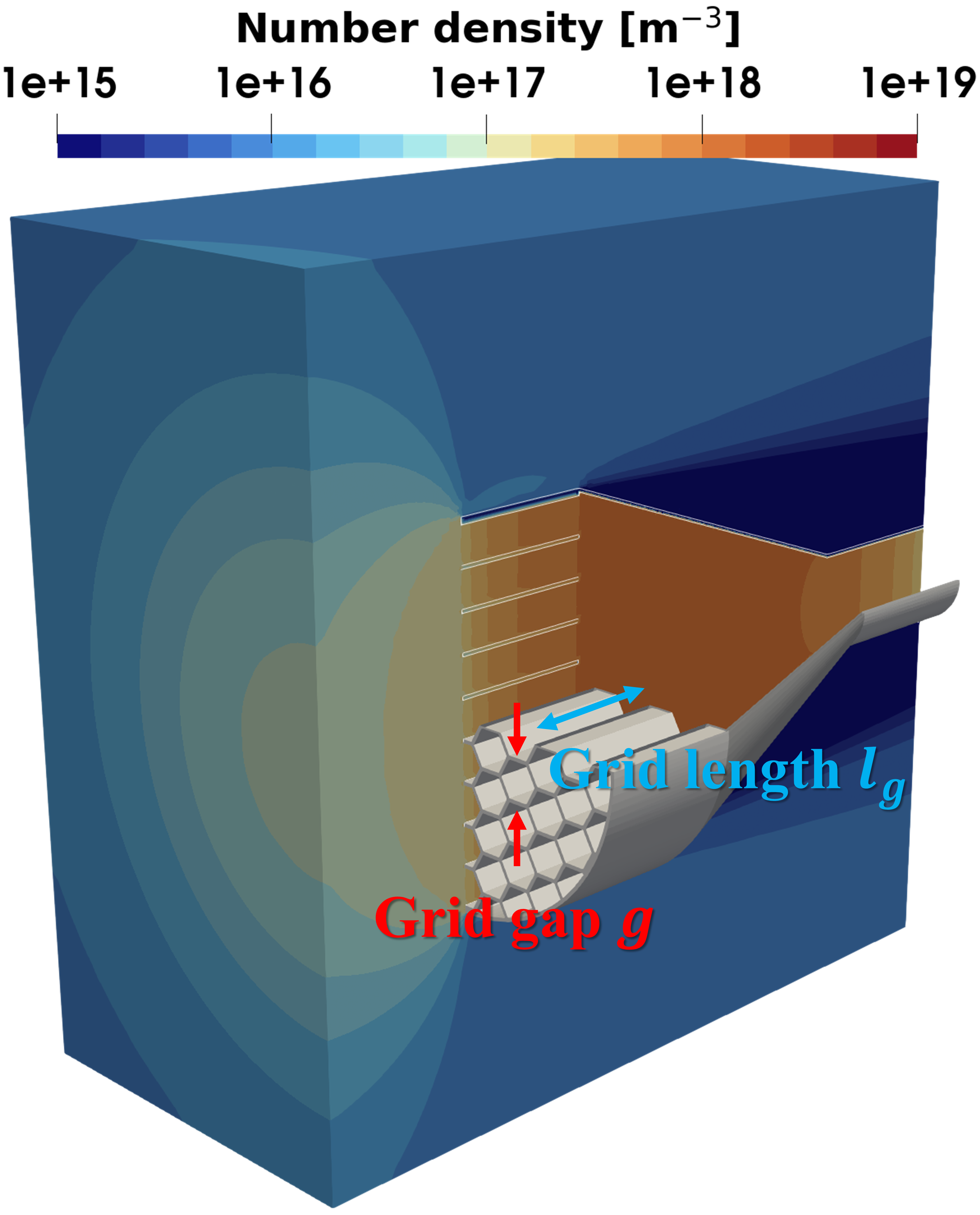}\\[-0.3em]
  {\small (a) Number density distribution.}
\end{minipage}\hfill
\begin{minipage}[t]{0.56\textwidth}
  \centering
  \includegraphics[width=\linewidth]{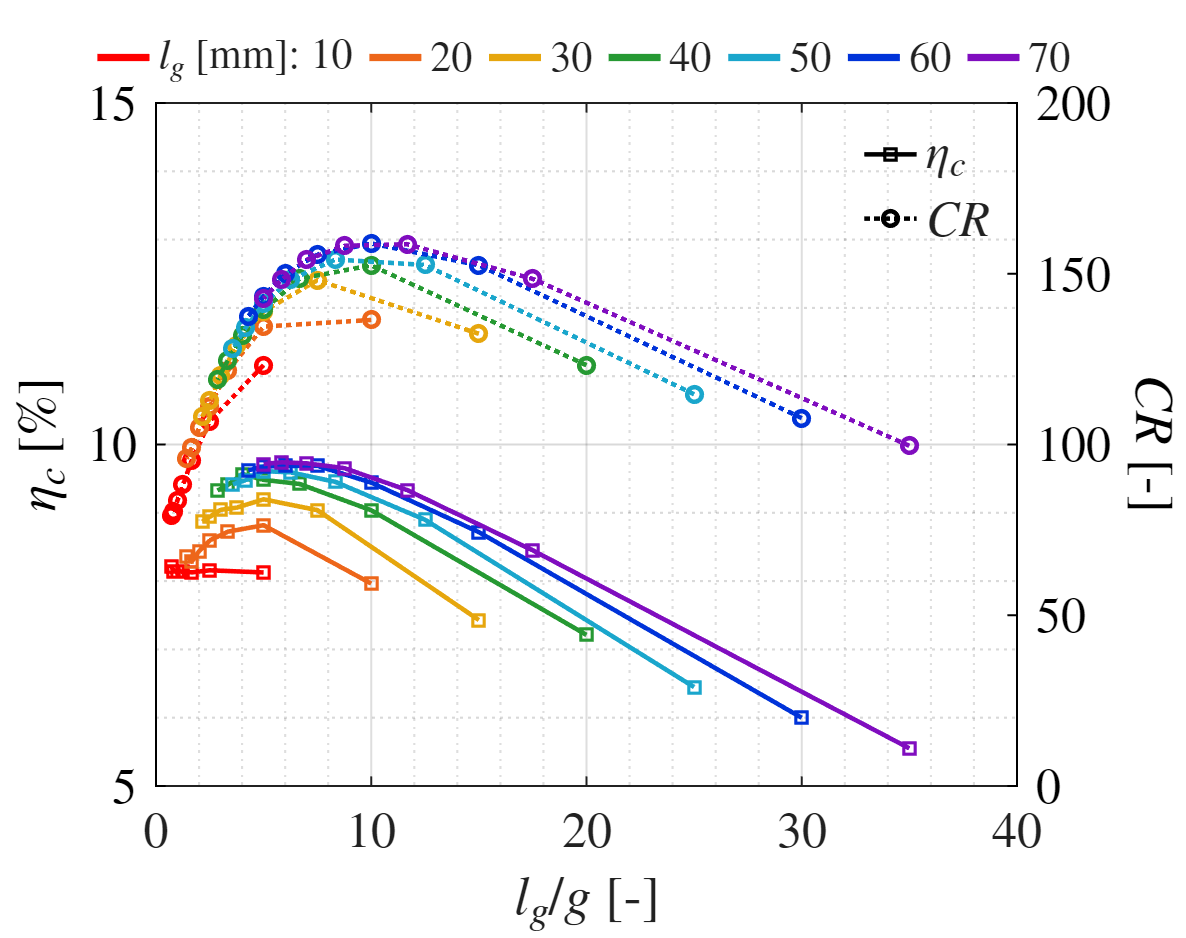}\\[-0.3em]
  {\small (b) Intake performance for different $l_g/g$.}
\end{minipage}
\caption{Flow field and performance of the passive intake, adapted from Moon \textit{et al.}~\cite{Moon2023vac}.}
\label{fig:intake_flow_performance}
\end{figure}

First, the numerical framework can be applied to characterize the relationship between intake geometry and performance. Among the intake components, the honeycomb grid strongly influences gas capture and compression. Fig.~\ref{fig:intake_flow_performance}(a) shows the number density distribution for a grid length of $l_g=40$ mm and a gap of $g=10$ mm. The grid confines the thermalized gas by transmitting the directed hyperthermal freestream more readily than the isotropic backflow. Fig.~\ref{fig:intake_flow_performance}(b) presents the capture efficiency $\eta_c$ and compression ratio $CR$ as functions of $l_g$ and $g$. Increasing $l_g$ and decreasing $g$ generally improve both performance metrics. However, an excessively narrow gap reduces the open inlet area and degrades performance. A favorable $l_g/g$ ratio therefore lies between 6 and 10. These results demonstrate that the framework can relate grid geometry and particle transport to intake performance, thereby enabling the identification of design parameters that maximize gas capture and compression.

\begin{figure}[htb!]
\centering
\begin{minipage}[t]{0.45\textwidth}
  \centering
  \includegraphics[width=\linewidth]{cond_nrho_contour2.jpg}\\[-0.3em]
  {\small (a) Number density distribution.}
\end{minipage}\hfill
\begin{minipage}[t]{0.53\textwidth}
  \centering
  \includegraphics[width=\linewidth]{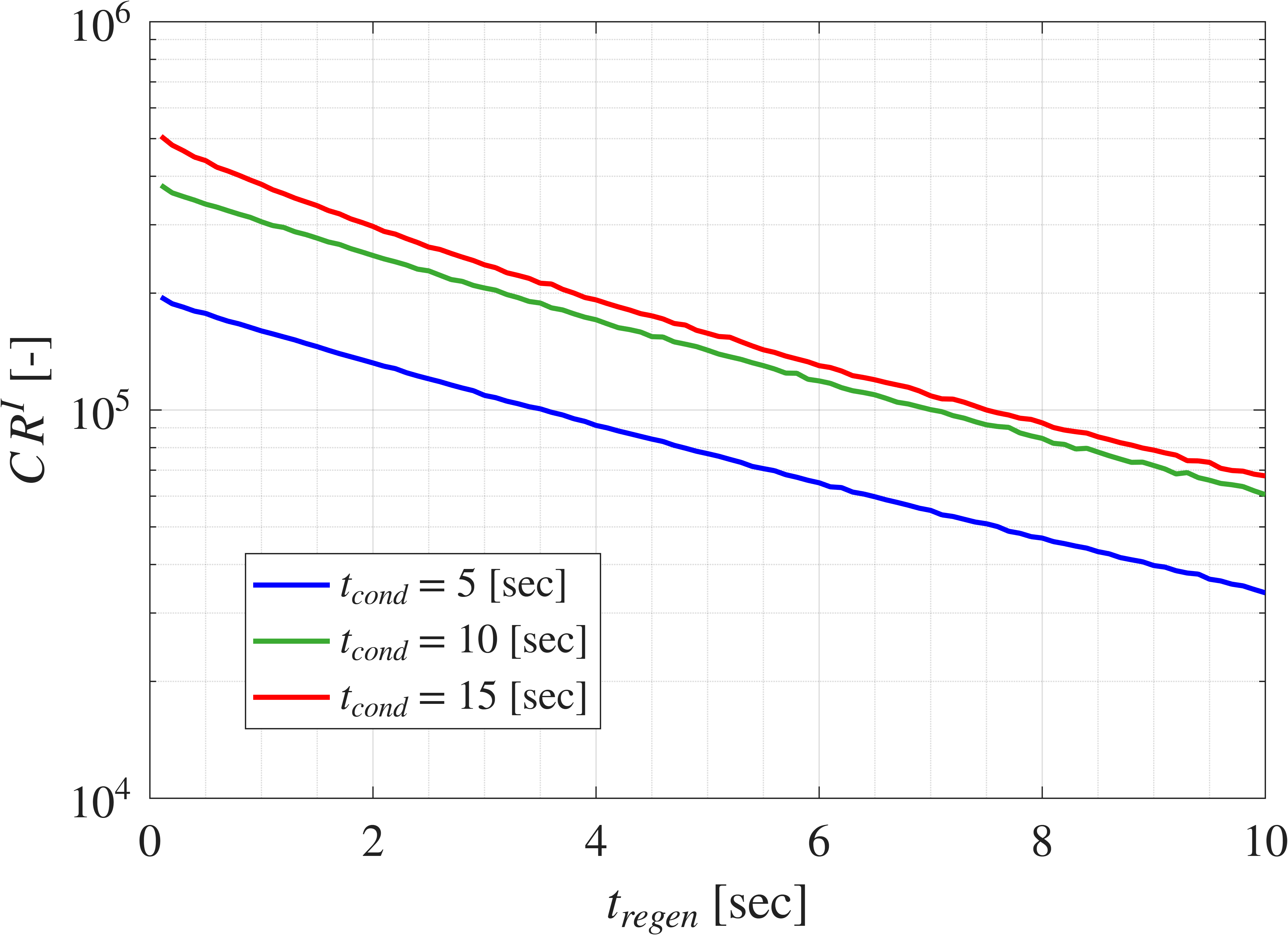}\\[-0.3em]
  {\small (b) $CR^I$.}
\end{minipage}
\caption{Flow structure and compression performance of the cryogenic flow channel, adapted from Moon \textit{et al.}~\cite{Moon2026ast}.}
\label{fig:flow_channel_cryo_performance}
\end{figure}

Second, the framework is applied to an active cryogenic flow channel that alternates between condensation and regeneration. During condensation, the captured atmospheric gas is deposited as a solid on a precooled cryopanel. During regeneration, the stored gas is sublimated at a higher temperature and supplied as gaseous propellant. Fig.~\ref{fig:flow_channel_cryo_performance}(a) shows the number density distribution during condensation. The number density increases as the flow passes through the intake but decreases near the cryopanel as particles condense on its surface. Fig.~\ref{fig:flow_channel_cryo_performance}(b) shows the instantaneous compression ratio $CR^I$ during regeneration, defined as the mean number density delivered to the thruster relative to the VLEO freestream number density. Previous studies of passive intakes with a simple tube flow channel report a maximum $CR$ of approximately 600~\cite{Moon2024ast}. In comparison, the initial $CR^I$ values of the cryogenic flow channel are approximately $2.0\times10^5$, $3.8\times10^5$, and $5.1\times10^5$ for condensation times of 5, 10, and 15 s, respectively. These values correspond to 330, 630, and 850 times the passive-intake maximum. For the 10 s condensation case, $CR^I$ decreases to $6.1\times10^4$ after 10 s of regeneration but remains more than 100 times higher than the passive-intake maximum. These results demonstrate that the cryogenic flow channel can provide greater pressurization than a passive intake.

\begin{figure}[htb!]
\centering
\begin{minipage}[t]{0.46\textwidth}
  \centering
  \includegraphics[width=\linewidth]{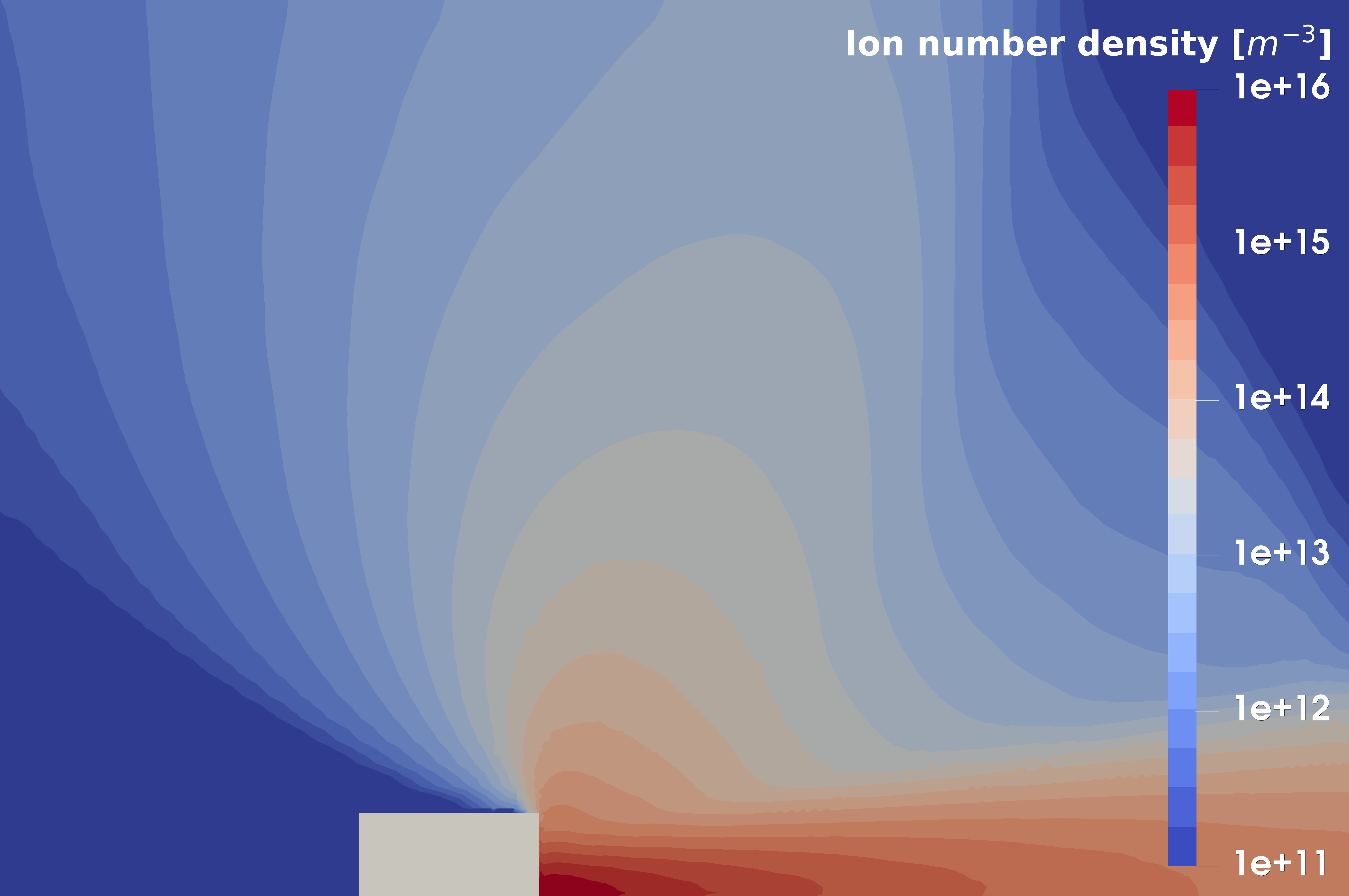}\\[-0.3em]
  {\small (a) $O^+$ ion number density distribution.}
\end{minipage}\hfill
\begin{minipage}[t]{0.45\textwidth}
  \centering
  \includegraphics[width=\linewidth]{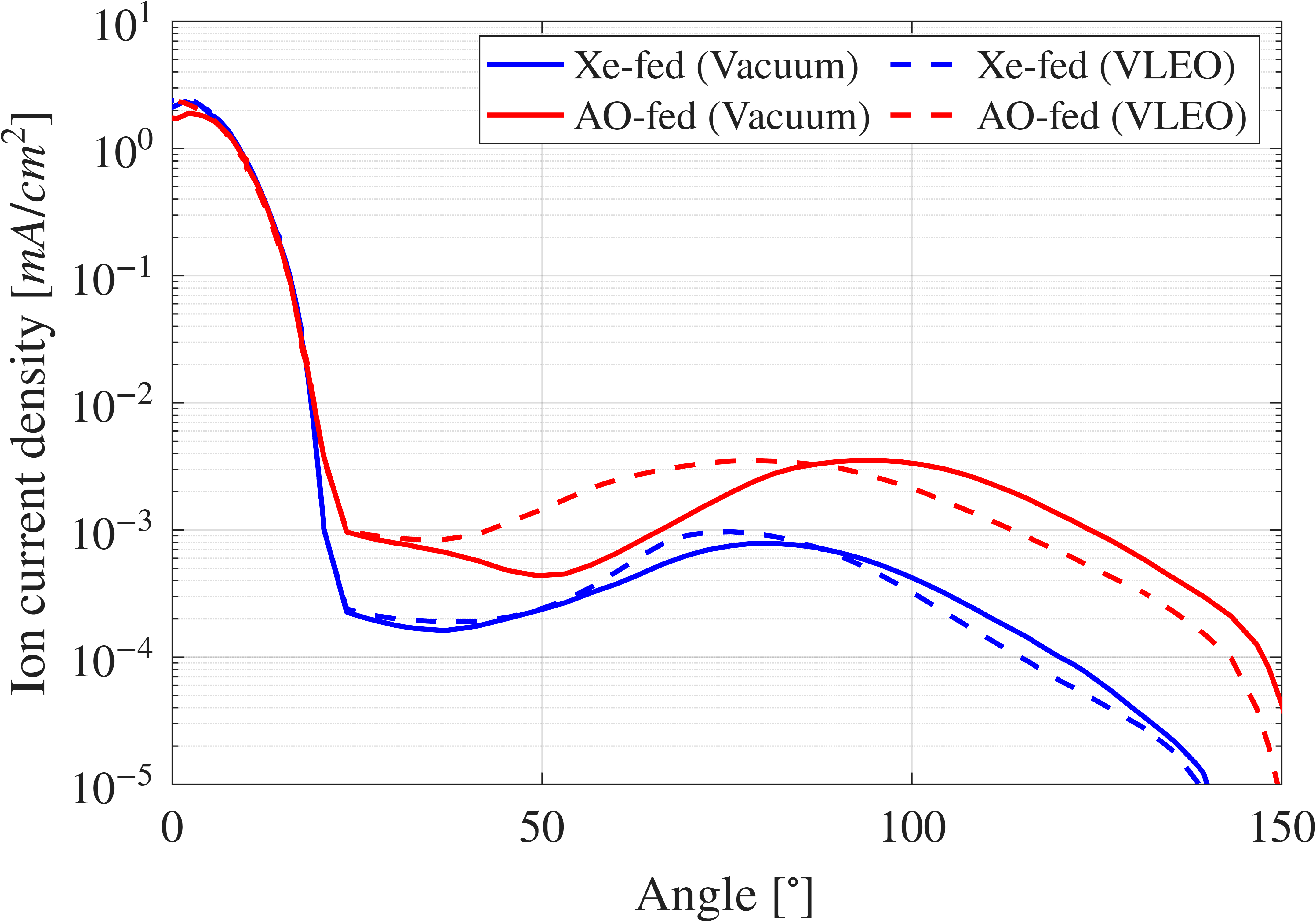}\\[-0.3em]
  {\small (b) Angular profiles of ion current density.}
\end{minipage}
\caption{Plasma plume characteristics under vacuum and VLEO conditions, adapted from Moon \textit{et al.}~\cite{Moon2023psst}.}
\label{fig:thruster_plume_characteristics}
\end{figure}

Third, the plasma plume and ion backflow from an RF ion thruster operating with atmospheric propellant are investigated. The framework couples the exhaust conditions predicted by a 0D analytical thruster model to the hybrid PIC--DSMC solver. Xenon-fed and AO-fed cases at the same mass flow rate are simulated to compare the plume characteristics of conventional EP and ABEP thrusters. Fig.~\ref{fig:thruster_plume_characteristics}(a) shows the ion number density distribution of the AO-fed plume, including a backflow wing formed by charge-exchange (CEX) ions outside the main beam. Fig.~\ref{fig:thruster_plume_characteristics}(b) compares the angular ion current density profiles of Xe- and AO-fed thrusters under vacuum and VLEO conditions. The main beam remains within approximately $20^\circ$, whereas the AO-fed case produces a backflow current density near $90^\circ$ that is 230\% greater than that of the Xe-fed case. The VLEO background shifts the backflow wing toward the main beam. It implies the importance of kinetic modeling of plasma plume behavior for ABEP thrusters.

\begin{figure}[htb!]
\centering
\begin{minipage}[t]{0.495\textwidth}
  \centering
  \includegraphics[width=\linewidth]{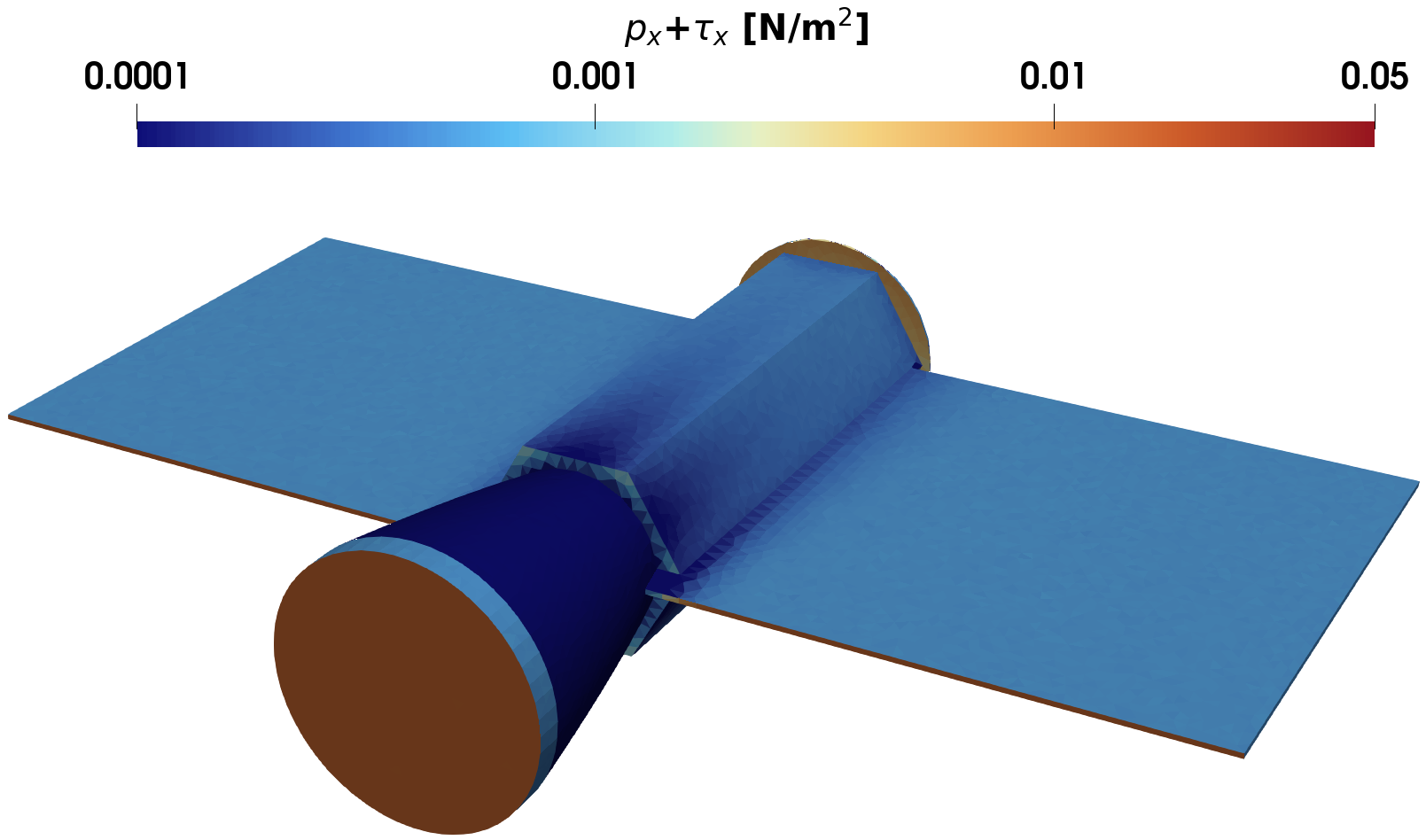}\\[-0.3em]
  {\small (a) Aerodynamic stress distribution.}
\end{minipage}\hfill
\begin{minipage}[t]{0.495\textwidth}
  \centering
  \includegraphics[width=\linewidth]{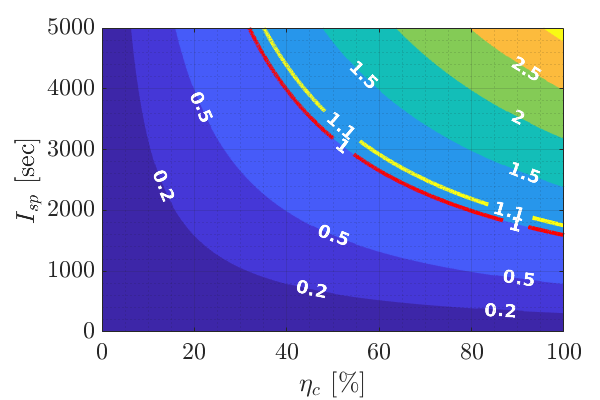}\\[-0.3em]
  {\small (b) Impulse margin $\gamma_I$ map.}
\end{minipage}
\caption{Spacecraft platform aerodynamic and maneuverability characteristics.}
\label{fig:spacecraft_drag_maneuverability}
\end{figure}

Finally, the framework is applied to a drag compensation feasibility assessment of an Earth-observation satellite platform operating at 200 km with ABEP. The reference case uses a 1 m-diameter intake, 9.23 m$^2$ of solar array area oriented parallel to the freestream, a thruster duty cycle of 0.9, and a specific impulse of 3000 s. Fig.~\ref{fig:spacecraft_drag_maneuverability}(a) shows that the aerodynamic stress is concentrated on the intake frontal surface and the exposed portions of the bus and solar arrays, resulting in a total drag of 21.8 mN. Fig.~\ref{fig:spacecraft_drag_maneuverability}(b) maps the impulse margin $\gamma_I$, defined as the thrust-to-drag impulse ratio, as a function of capture efficiency $\eta_c$ and specific impulse $I_{sp}$. At the assumed $\eta_c=70\%$, the $\gamma_I=1.1$ contour requires $I_{sp}\approx2500$ s; the specified thruster with $I_{sp}=3000$ s provides complete drag compensation with a 10\% impulse margin. These results demonstrate that the framework links spacecraft aerodynamics and intake performance to propulsion requirements.

\section{Conclusion}


This study establishes a DSMC-centered numerical framework for analyzing ABEP propellant transport in VLEO. The framework uses the SPARTA DSMC code and incorporates supplementary physical models to resolve the multiphysics processes involved in ABEP propellant transport. Its applications demonstrate that intake geometry-performance dependence can be characterized, and that cryogenic condensation and regeneration can provide greater pressurization than a passive flow channel. The atmospheric propellant and the VLEO background can significantly alter ion backflow in the plasma plume. At the platform level, the framework uses aerodynamic drag and intake performance to assess the feasibility of complete drag compensation. The resulting workflow provides a consistent framework for linking kinetic propellant transport through the ABEP subsystems to spacecraft-level performance and feasibility. Future work will develop AO gas–surface chemistry models to improve predictive accuracy.

\begin{credits}
\subsubsection{\ackname} 
This work was supported by the Agency for Defense Development of the Korean Government (UG233092TD).

\end{credits}
%
%
%
%

\end{document}